\documentclass[11pt]{article}
\usepackage[margin=1in]{geometry}
\usepackage[T1]{fontenc}
\usepackage[utf8]{inputenc}
\usepackage{lmodern}
\usepackage{microtype}
\usepackage{graphicx}
\usepackage{amsmath}
\usepackage{booktabs}
\usepackage{tabularx}
\usepackage{caption}
\usepackage[numbers,square,comma,sort]{natbib}
\usepackage{xcolor}
\usepackage{hyperref}

\hypersetup{
    colorlinks=true,
    linkcolor=black,
    citecolor=black,
    urlcolor=blue,
    pdftitle={Rethinking Multimodal Assessment of Anxiety: A Pilot Study on Binaural Beats Embedded in Classical Music},
    pdfkeywords={binaural beats, music listening, state anxiety, multimodal assessment, measurement agreement, eye-blink, facial action units, affective computing, digital mental health}
}

\newcolumntype{L}{>{\raggedright\arraybackslash}X}

\newif\ifredmarks
\redmarkstrue
\ifredmarks
  
  \newcommand{\redcite}[1]{\textcolor{red}{\hypersetup{citecolor=red}\cite{#1}}}
\else
  
  \newcommand{\redcite}[1]{\cite{#1}}
\fi

\title{\textbf{Rethinking Multimodal Assessment of Anxiety:\\A Pilot Study on Binaural Beats\\Embedded in Classical Music}}
\author{
Sarah S. Jo$^{*},$
Yuxuan Liu$^{*},and$
Youngjun Cho\\[0.5em]
{
\small$^{*}$Co-first authors
}
}

\date{}

\begin{document}
\maketitle

\begin{abstract}
Low-cost, non-invasive auditory interventions such as music listening and binaural beat stimulation have been widely explored for their potential to alleviate state anxiety, and a growing number of studies combine the two. Given that the benefit of adding beats to music is likely to be subtle, an important question is how to interpret the findings when subjective, behavioural and physiological measures of the same intervention show different results. Here, we report an exploratory pilot study ($n=24$, between-subject) on 10 Hz binaural beats embedded in classical music, compared with the same music alone and with no intervention, and examine how far the different measures agreed. Music with beats showed the largest reductions in self-reported anxiety (Profile of Mood States) and eye-blink rate, followed by music alone. However, only blink rate offered emerging evidence that beats add to music ($p=0.021$), whereas self-report did not ($p=0.317$), and reaction time and lip stretcher (AU20) intensity did not differ significantly between the groups. Three existing studies with a comparable design show a similar pattern, as the measure that best distinguished music with beats from music alone was different in each of them. We discuss what may have limited each measure in the pilot, possibly a floor effect in self-report, visual attention during the facial recordings, practice effects in reaction time, and very few lip stretcher movements. We then recommend that future studies report the agreement between measures, test the sensitivity of each measure beforehand, and have sufficient statistical power to compare music with and without beats. The raw data of the pilot are no longer available, and the findings should therefore be interpreted as exploratory. We aim to inform future research on scalable mental wellbeing interventions and more robust evaluation frameworks.

\end{abstract}


\section{Introduction}

Anxiety disorders are among the most burdensome mental disorders worldwide, and the COVID-19 pandemic was estimated to have added 76.2 million cases in 2020 alone~\cite{covid2021burden}. This has prompted growing interest in low-cost, scalable and non-invasive interventions for mental wellbeing, ranging from wearable interfaces for anxiety regulation~\cite{liu2025shapeband} to auditory approaches such as music listening and binaural beat stimulation. The latter have received sustained attention due to their accessibility, as they require little more than a pair of headphones. Music interventions have been found to improve both physiological and psychological outcomes related to stress~\cite{dewitte2020effects}, while \textit{binaural beats}, perceptual phenomena generated by presenting slightly different frequencies to each ear, have been investigated for their potential to influence cognition and mood~\cite{chaieb2015auditory}. A meta-analysis by Garcia-Argibay et al.\ reported a medium overall effect size ($g=0.45$) for binaural beat exposure in cognitive, anxiety and pain outcomes~\cite{garciaargibay2019efficacy}, further supporting the potential of this approach.

A growing number of studies have combined music and beats into a single intervention. For example, binaural beats embedded in a soundtrack reduced anxiety before day case surgery more than the identical soundtrack without beats~\cite{padmanabhan2005prospective}. Similar designs have been used during cataract surgery~\cite{wiwatwongwana2016effect}, bronchoscopy~\cite{opartpunyasarn2022effect} and pterygium surgery~\cite{ratanalerdnawee2025nurse}, and in online studies with people taking anxiolytics~\cite{mallik2022effects} and people with moderate trait anxiety~\cite{venkatesan2026music}, the latter using monaural beats. However, the findings are not uniform. The added benefit of beats for self-reported anxiety was significant in some of these studies but not in others, was found in participants with moderate trait anxiety but not in those with high trait anxiety~\cite{mallik2022effects}, and was reversed when the beats were too salient~\cite{venkatesan2026music}. This suggests that the effect of adding beats to music is subtle and depends on the context.

The evaluation of such subtle interventions presents a persistent methodological challenge: subjective self-report, behavioural performance and physiological signals each capture a different aspect of an anxious state, and they do not always converge~\cite{mauss2009measures}. This raises important questions about how the effectiveness of an intervention should be assessed and interpreted, particularly when the expected effect sizes are modest. When these measures show different results, the conclusion can depend on which of them is given more weight, and we therefore argue that the results need to be interpreted together with the sensitivity of each measure in a given study. This is particularly relevant to affective computing and digital mental health, where passive and low-cost interventions are often assessed using heterogeneous data sources. For example, in our recent study on app-based mindfulness, ratings of state anxiety alone would have missed differences in physiological recovery from acute stress between listening and colouring~\cite{differentroutes2026}. The methodological considerations we raise here also extend beyond auditory interventions to other emerging modalities, including gamified approaches that exploit attention bias modification for mood regulation~\cite{yeh2025uplifting}.

In this paper, we report an exploratory pilot study that investigated the effect of embedding alpha-frequency binaural beats within classical music on state anxiety, using one subjective, one behavioural and two camera-based physiological measures. Rather than positioning the pilot as definitive evidence of efficacy, we use it as a case study to examine how different measures respond to a subtle auditory intervention. It should be noted that this pilot was conducted several years prior to the preparation of this manuscript, and the more recent studies discussed here informed our interpretation and not the original design.

The present paper contributes to this body of work in three ways. First, we provide preliminary empirical observations on binaural beats embedded in classical music, drawing on subjective, behavioural and physiological measures. Second, we examine how far these measures agreed and what may have limited each of them, and discuss this in relation to existing studies. Third, we provide practical recommendations for the design and reporting of future studies.

\section{Background}

\subsection{Binaural Beats and Anxiety}

Binaural beats arise when two tones of slightly different frequencies are presented separately to each ear, producing a perceived oscillation at the difference frequency~\cite{chaieb2015auditory}. This phenomenon has mainly been studied in relation to its capacity to entrain cortical rhythms, with the hypothesis that brain activity follows the frequency of the beat~\cite{ingendoh2023binaural}. Among the frequency bands investigated, alpha-range binaural beats (8 to 12~Hz) have been of particular interest for anxiety reduction, as alpha activity is broadly associated with states of relaxation and meditation~\cite{zulkurnaini2012comparison, ramdinmawii2017effect}. For example, Mohd Puzi et al.\ observed an increase in alpha activity and a decrease in beta activity after 33 students listened to a 10~Hz binaural beat~\cite{puzi2013alpha}.

Several studies have provided evidence for the anxiolytic potential of binaural beats. Padmanabhan et al.\ found that a soundtrack with binaural beats reduced pre-operative anxiety by 26.3\%, compared with 11.1\% for the identical soundtrack without beats and 3.8\% for no intervention~\cite{padmanabhan2005prospective}. Isik et al.\ reported a significant reduction in dental anxiety before surgery after only 10 minutes of listening to a 9.3~Hz beat, with no change in the control group~\cite{isik2017effectiveness}. A recent meta-analysis of studies with surgical patients also found that binaural beats reduced anxiety compared with blank audio (14 studies, standardised mean difference of $-1.38$) and with audio without beats (8 studies, standardised mean difference of $-1.01$), although the results varied substantially between the studies ($I^2$ above 90\% in both)~\cite{xiong2025binaural}.

The evidence for the underlying mechanism is less clear. In a systematic review by Ingendoh et al., only five of 14 studies supported brainwave entrainment~\cite{ingendoh2023binaural}. Intracranial recordings showed that power and phase synchronisation decreased more often than they increased during beat stimulation~\cite{becher2015intracranial}, and binaural beats entrained the cortex only weakly compared with monaural beats, with no change in mood~\cite{orozcoperez2020binaural}. In a recent study with patients before surgery, state anxiety decreased more with binaural beats than without, while alpha power did not differ between the groups and only a small effect was found on alpha phase locking~\cite{ostertag2025binaural}. Given this, binaural beats may reduce anxiety without clear signs of entrainment, and both should be measured if the mechanism is of interest.

\subsection{Binaural Beats Embedded in Music}

The use of music for stress reduction is well supported. Two meta-analyses of 104 randomised controlled trials reported significant effects of music interventions on both physiological ($d=0.380$) and psychological ($d=0.545$) outcomes related to stress, and these effects depended on the type of outcome~\cite{dewitte2020effects}. Classical music, in particular, has been investigated for its potential to induce calm states. Ramdinmawii and Mittal compared eight genres of music and found that the effect of classical music was highest for the meditation state~\cite{ramdinmawii2017effect}, and Zulkurnaini et al.\ reported an increase in alpha activity when participants listened to Pachelbel's Canon, although the increase was smaller than for Al-Quran recitation~\cite{zulkurnaini2012comparison}. Likewise, Feng et al.\ found that slow-tempo classical music relieved math anxiety, while fast-tempo music did not~\cite{feng2014classical}. However, a meta-analysis of 14 studies on healthy individuals recovering from a laboratory stressor, the setting most similar to our pilot, found no significant overall effect of music listening ($g=0.15$, 95\% CI $[-0.21, 0.52]$)~\cite{adiasto2022music}.

To understand whether beats add to the effect of music, music with embedded beats needs to be compared with the same music without beats. Table~\ref{tab:studies} summarises three randomised studies that made this comparison for binaural beats using both self-report and physiological measures. All three used a beat that was lowered to 10~Hz within the first 10 minutes and then kept constant, the same frequency as in our pilot. Although the three studies are similar in design, their results were different. In the first study, self-reported anxiety and systolic blood pressure did not differ significantly between music with beats and music alone, while the difference in heart rate was at the borderline of significance ($p=0.050$)~\cite{wiwatwongwana2016effect}. In the second, a significant difference was found in systolic blood pressure but not in self-reported anxiety~\cite{opartpunyasarn2022effect}, and in the third, it was found in self-reported anxiety but not in the physiological measures~\cite{ratanalerdnawee2025nurse}. Given this, the answer to whether beats add to music could have been different if any of these studies had used only one type of measure.

\begin{table}[t]
\centering
\small
\caption{Existing studies that compared music with embedded binaural beats against music alone using both self-report and physiological measures. Values are the reported mean changes for music with beats versus music alone, with the reported $p$ value of this comparison below. The number of patients includes all groups of a study. STAI-S: state scale of the State-Trait Anxiety Inventory.}
\label{tab:studies}
\begin{tabularx}{\textwidth}{@{}l L l l l@{}}
\toprule
Study & Setting & Self-report & Heart rate & Systolic blood \\
 & & (STAI-S) & (beats/min) & pressure (mmHg) \\
\midrule
Wiwatwongwana et al.~\cite{wiwatwongwana2016effect} & Cataract surgery & $-9.0$ vs $-7.0$ & $-5.3$ vs $-1.5$ & $-3.2$ vs $-3.3$ \\
 & (141 patients) & $p=0.085$ & $p=0.050$ & $p=1.000$ \\
\addlinespace
Opartpunyasarn et al.~\cite{opartpunyasarn2022effect} & Bronchoscopy & $-7.26$ vs $-3.92$ & $+3.32$ vs $+5.21$ & $-9.89$ vs $+4.68$ \\
 & (112 patients) & $p=0.282$ & $p=1$ & $p=0.005$ \\
\addlinespace
Ratanalerdnawee et al.~\cite{ratanalerdnawee2025nurse} & Pterygium surgery & $-9.7$ vs $-4.0$ & $-5.3$ vs $-1.7$ & $-8.9$ vs $-4.1$ \\
 & (105 patients) & $p<0.001^{a}$ & $p=0.067$ & $p=0.295$ \\
\bottomrule
\end{tabularx}
\vspace{2pt}

\parbox{\textwidth}{\footnotesize $^{a}$ Taken from the results table of this study, where the 95\% confidence intervals of the two groups do not overlap. The text of the same study describes this difference as non-significant.}
\end{table}

Other studies used self-report only. Mallik and Russo found that music with theta-frequency beats reduced cognitive state anxiety more than music alone in participants with moderate trait anxiety, while the conditions did not clearly differ in those with high trait anxiety~\cite{mallik2022effects}. Venkatesan et al.\ found that monaural beats embedded within music reduced self-reported anxiety whereas beats alone did not~\cite{venkatesan2025beating}. This supports the combination of beats and music, although the contribution of the beats remained unclear as the study did not include music alone. Their follow-up study included this condition and found that beats improved the effect of music when their salience was low or moderate (standardised $\beta=-0.46$ in both cases), whereas music with highly salient beats was less effective than music alone~\cite{venkatesan2026music}. A recent systematic review of music and binaural beat interventions for young adults, a population similar to that of our pilot, also pointed out that the evidence is limited by heterogeneity and small samples~\cite{elnazer2026music}.

\subsection{Assessing Anxiety: Subjective, Behavioural and Physiological Measures}

The assessment of state anxiety typically relies on one or more of three broad categories of measurement: subjective self-report, behavioural and physiological indicators. Each has its own strengths and limitations. Self-report instruments such as the Profile of Mood States (POMS)~\cite{mcnair1971manual} and the State-Trait Anxiety Inventory (STAI) are widely used and offer high face validity, but they are susceptible to subjectivity and possible bias. Behavioural cues, such as reaction time in attentional control tasks, draw on the well-established relationship between anxiety and attentional control~\cite{derryberry2002anxiety, eysenck2007anxiety}. However, reaction time is influenced by many factors beyond anxiety, including practice, which can introduce noise. Physiological measures (eg, heart rate variability and respiration) and facial action unit (AU) analysis offer the advantage of being relatively unobtrusive and less susceptible to conscious manipulation, and some of them, such as eye activity, mouth activity and heart rate, can be captured from facial videos in a contact-free manner~\cite{giannakakis2017stress}. Furthermore, advances in smartphone-based physiological sensing have shown that perceived stress can be detected from 20-second measurements of photoplethysmography and thermal imaging~\cite{cho2019instant}, which further expands the range of modalities available for affective assessment but also makes it more challenging to integrate them.

Two camera-based measures were used in our pilot. The first is spontaneous eye-blink rate, which has been reported to be higher in patients with panic disorder than in controls~\cite{kojima2002blink} and higher during high state anxiety~\cite{harrigan1996facial}. However, blink rate is not specific to anxiety, given that it is also increased in depression~\cite{mackintosh1983blink} and is inhibited when people attend to a film clip~\cite{maffei2019spontaneous}. More recent work has demonstrated that the time-frequency patterns of spontaneous blinking are sensitive to task difficulty while blink rate is not~\cite{cho2021rethinking}, suggesting that eye-blink captures a broader set of processes beyond anxiety alone and that a simple count can oversimplify them. The second measure is the intensity of AU20 (lip stretcher), as defined in the Facial Action Coding System~\cite{ekman1978facial}. AU20 is one of the fear-related facial actions, which have been observed more often during high state anxiety~\cite{harrigan1996facial}. It should be noted, however, that people express the same emotion in different ways depending on the situation, and the same facial movement can appear with different emotions~\cite{barrett2019emotional}.

A critical challenge is that these different measures do not always agree. In their review of emotion measures, Mauss and Robinson concluded that subjective, behavioural and physiological responses are only loosely related to each other and that none of them can be treated as a reference for the others~\cite{mauss2009measures}. This issue is particularly relevant for subtle interventions, where effect sizes may fall below the sensitivity threshold of certain measures. The intensity of an emotion may also play a role, as Brown et al.\ found the highest coherence between subjective experience and physiology during the most intense film clip~\cite{brown2020coherence}. In the literature on auditory stimulation, a systematic review of 31 studies reported mixed or insufficient evidence for cardiac, electrodermal and pupillary responses in relation to cognitive performance~\cite{chee2024effects}, and another study found that binaural beats improved physiological recovery from a stressor compared with silence, although this did not depend on the beat frequency as expected~\cite{hautus2021binaural}. In our earlier work, we also found low correlations between self-reported stress and existing cardiovascular metrics from short measurements~\cite{cho2019instant}.

\section{Pilot Study}

\subsection{Design}

A between-subject experimental design was used with three conditions: (A) classical music with embedded alpha-frequency binaural beats, (B) the same classical music alone, and (C) no intervention (hereafter, Groups A, B and C). The comparison between Groups A and B shows whether the beats add to the effect of music, while Group C shows how much change can be expected from repeated measurement alone. The between-subject design was chosen to avoid confounding factors related to familiarity with the musical stimulus, as a within-subject design would have required participants to hear the same piece of classical music across multiple conditions, and repeated exposure to a piece of music has been shown to change the emotional arousal it evokes~\cite{vandenbosch2013familiarity}. A total of 24 participants (21 female, 3 male; aged 18 to 30; all non-music majors) were randomly assigned to the three groups, with the constraint that biological sex ratios were matched across conditions (7 female, 1 male per group). The study protocol was approved by the University College London Interaction Centre Ethics Committee (ID Number: UCLIC\_1920\_006\_Staff\_Cho\_).

\subsection{Measures}

Four types of measures were used to monitor anxiety-related changes. The first was a subjective questionnaire, the Tension-Anxiety subscale of the POMS, which in its standard form consists of nine items rated from 0 to 4 with a possible total score of 0 to 36. The second was reaction time from a visual search task, in which participants identified a target among distractors across varying set sizes (30, 38, 46 and 58 items). The other two measures, spontaneous eye-blink rate and the intensity of AU20 (lip stretcher), were extracted from facial video recordings using OpenFace 2.0~\cite{baltrusaitis2018openface}. The recordings were collected during a 3-minute cloud-watching video presented before and after the intervention, and AU20 intensity was sampled once per second.

\subsection{Materials}

The binaural beat stimulus was generated using Audacity by combining two carrier tones at 400~Hz (left channel) and 410~Hz (right channel), producing a 10~Hz alpha-frequency beat. This frequency was selected based on prior work that found an increase in alpha activity after listening to a 10~Hz binaural beat~\cite{puzi2013alpha}. For the classical music stimulus, Beethoven's \textit{Romance No.~2 in F major} was selected following pilot testing against the \textit{Andante} of Mozart's KV~545. The selection was guided by considerations of relaxation potential, low familiarity among non-music majors, and listening preference. In the combined condition (Group A), the binaural beat was embedded within the classical music and delivered as a dual-channel audio track. Participants under all conditions were permitted to adjust the volume independently.

\subsection{Procedure}

All participants went through the same stages in a fixed order. They first played a timed visual search game, which served both to induce mild state anxiety through time pressure and to establish a baseline reaction time. They then completed the POMS Tension-Anxiety subscale and watched a looping cloud video for 3 minutes while their face was recorded. During the subsequent 10-minute intervention period, Group A listened to the music with embedded beats via headphones, Group B listened to the same music without beats, and Group C received no auditory intervention. Participants were asked to close their eyes during this period, and the camera recording was turned off. After the intervention, they repeated the POMS subscale and the 3-minute facial recording, and then played a second visual search game with rearranged target positions. The session ended with a brief semi-structured interview, which is not reported here. Participants were not informed about the binaural beat component or the differences between the group conditions.

\subsection{Analysis}

Self-report was compared between the groups using chi-square tests on the number of participants who reported a score of zero after the intervention. Given that the expected cell counts were below five, we also conducted Fisher's exact tests on the same numbers. The decrease in blink rate (before minus after) was compared using a one-way ANOVA followed by post-hoc comparisons. The raw data are no longer available due to institutional data retention limitations, and further details are given in the Transparency Statement.

\section{Results}

Consistent directional trends were observed across the four measures. Group A generally showed the largest reduction in anxiety-related indicators, followed by Group B, with smaller changes in Group C. Table~\ref{tab:values} shows the self-report scores and the decrease in blink rate for each group.

\begin{table}[t]
\centering
\small
\caption{Self-report and blink rate in each group ($n=8$ per group). Values are the median [lower quartile, upper quartile], with the range below.}
\label{tab:values}
\begin{tabularx}{\textwidth}{@{}L l l l@{}}
\toprule
 & Group A & Group B & Group C \\
 & (music with beats) & (music alone) & (no intervention) \\
\midrule
POMS Tension-Anxiety, before & 4.5 [2.5, 6.0] & 3.5 [2.0, 5.5] & 4.5 [2.0, 6.0] \\
 & 1 to 9 & 1 to 6 & 1 to 8 \\
\addlinespace
POMS Tension-Anxiety, after & 0.0 [0.0, 1.0] & 1.0 [0.0, 2.5] & 3.5 [2.5, 4.0] \\
 & 0 to 2 & 0 to 3 & 2 to 4 \\
\addlinespace
Participants with a score of zero after & 5 of 8 & 3 of 8 & 0 of 8 \\
\addlinespace
Decrease in blink rate (before minus after) & 6.5 [4.0, 16.5] & 2.5 [1.2, 4.0] & 0.9 [$-0.3$, 1.5] \\
 & 2.0 to 20.0 & 1.0 to 5.0 & $-7.0$ to 3.0 \\
\bottomrule
\end{tabularx}
\end{table}

\subsection{POMS Tension-Anxiety Scores}
\label{sec:poms}

\begin{figure}[t]
    \centering
    \includegraphics[width=0.68\textwidth]{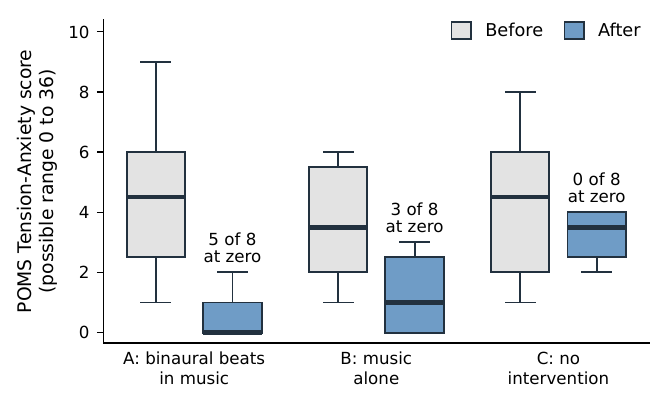}
    \caption{POMS Tension-Anxiety scores before and after the intervention across the three groups ($n=8$ per group). Boxes show the median and quartiles, and whiskers show the range. The number of participants with a score of zero after the intervention is given above each box.}
    \label{fig:poms}
\end{figure}

Figure~\ref{fig:poms} shows the POMS Tension-Anxiety scores before and after the intervention across the three groups. All participants in Group A showed reductions in self-reported anxiety following the intervention, with five of eight participants reporting a score of zero and the median decreasing from 4.5 to 0. In comparison, three of eight participants in Group B and none in Group C reported a score of zero, and the median decreased from 3.5 to 1 in Group B and from 4.5 to 3.5 in Group C (Table~\ref{tab:values}).

A chi-square test on the number of participants with a score of zero indicated a significant difference between Groups A and C ($\chi^2(1, N=16)=7.27$, $p=0.007$), while the difference between Groups B and C approached significance ($\chi^2(1, N=16)=3.69$, $p=0.055$) and the difference between Groups A and B was not significant ($\chi^2(1, N=16)=1.00$, $p=0.317$). Fisher's exact test, which is more suitable for small samples, showed the same pattern with higher $p$ values (A versus C: $p=0.026$; B versus C: $p=0.200$; A versus B: $p=0.619$).

\subsection{Eye-Blink Rate}
\label{sec:br}

\begin{figure}[t]
    \centering
    \includegraphics[width=0.68\textwidth]{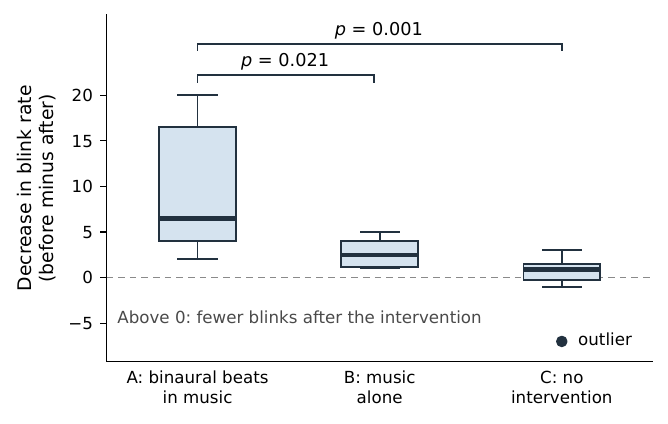}
    \caption{Decrease in eye-blink rate after the intervention across the three groups ($n=8$ per group). Higher values indicate greater decreases in blink rate. Boxes show the median and quartiles, and whiskers show the range without the outlier in Group C (filled circle). Brackets show significant differences.}
    \label{fig:br}
\end{figure}

Eye-blink rate showed a directional pattern consistent with the POMS findings (Figure~\ref{fig:br}, Table~\ref{tab:values}). Participants in Group A exhibited the largest decrease, followed by Group B and Group C, with median decreases of 6.5, 2.5 and 0.9, respectively. All participants in the two listening groups blinked less after the intervention, while the changes in Group C ranged from $-7.0$ to 3.0. A one-way ANOVA revealed a significant overall group effect ($p<0.05$), and post-hoc comparisons indicated a significant difference between Groups A and B ($p=0.021$) and between Groups A and C ($p=0.001$).

Blink rate was the only measure that showed a significant difference between music with beats and music alone. However, this result should be interpreted with caution, given that the decrease varied considerably more between participants in Group A than in the other two groups, while a one-way ANOVA assumes comparable variances. We therefore consider this difference as emerging evidence that needs to be confirmed with a larger sample.

\subsection{Reaction Time}

Reaction time improvements (ie, faster performance on the second visual search game relative to the first) were observed across all groups, including the no-intervention group. While Group A showed the largest mean improvement, the differences between the groups were not statistically significant. This is not unexpected, given that practice effects and task habituation would be anticipated to influence reaction time irrespective of the intervention received.

\subsection{AU20 Intensity}

AU20 intensity revealed modest directional trends broadly consistent with the other measures, but the differences between the groups were small and did not reach statistical significance. The distribution of AU20 intensity values was also skewed, with a high proportion of values close to zero across all groups, suggesting limited sensitivity of this particular action unit to the subtle affective changes expected from the intervention.

\subsection{Summary of Patterns}

Group A showed the most favourable outcomes across the four measures, in general followed by Group B and then Group C. However, the strength and statistical reliability of these patterns varied substantially across the measures (Table~\ref{tab:summary}). The strongest and most consistent effects were observed in self-report and blink rate, while reaction time and AU20 intensity exhibited weaker and less reliable differentiation between the groups.

\begin{table}[t]
\centering
\small
\caption{Summary of the results for each measure. n.s.: not significant.}
\label{tab:summary}
\begin{tabularx}{\textwidth}{@{}l >{\raggedright\arraybackslash}p{2.1cm} >{\hsize=0.92\hsize}L >{\hsize=0.92\hsize}L >{\hsize=1.16\hsize}L@{}}
\toprule
Measure & Order of change & Music with beats versus no intervention & Music with beats versus music alone & Possible limitation \\
\midrule
Self-report (POMS) & A $>$ B $>$ C & Significant ($p=0.007$; exact test $p=0.026$) & n.s.\ ($p=0.317$; exact test $p=0.619$) & Floor effect: low scores before the intervention \\
\addlinespace
Blink rate & A $>$ B $>$ C & Significant ($p=0.001$) & Significant ($p=0.021$) & Affected by visual attention; large variation in Group A \\
\addlinespace
Reaction time & A largest & n.s. & n.s. & Practice effects \\
\addlinespace
AU20 intensity & A $>$ B $>$ C (modest trend) & n.s. & n.s. & Many values close to zero \\
\bottomrule
\end{tabularx}
\end{table}

\section{Discussion}

This pilot study provides an example of the challenges in evaluating subtle auditory interventions for anxiety reduction. While the overall pattern of results suggests that embedding binaural beats within classical music may offer additional benefits over music alone, the sample was too small to establish this, and the variability across the four measures raises several methodological points. In this section, we discuss these points in relation to the existing literature, and then provide practical recommendations.

\subsection{Agreement Between Measures}

In our pilot, self-report and eye-blink rate showed consistent reductions, whereas reaction time and AU20 exhibited weaker or more variable effects. This was not a difference between subjective and physiological measures, as blink rate and AU20 were extracted from the same recordings but showed different results. Self-report and blink rate also led to different results on whether the beats added to the effect of music, as a significant difference was only found in blink rate. This can be partially explained by differences in the temporal resolution of these channels: self-report instruments are designed to capture the overall experience of anxiety, while the other measures may be influenced by a wider range of confounding factors and may require longer exposure durations or stronger stimuli to yield detectable changes. It should be noted that the absence of convergent effects does not necessarily imply that the intervention was ineffective, as it may reflect the differing thresholds at which the measures respond to affective change. This is consistent with earlier findings that measures of emotion are not interchangeable~\cite{mauss2009measures} and that the effect of music interventions depends on the type of outcome~\cite{dewitte2020effects}.

Considering the small sample of our pilot, we cannot rule out that these differences occurred by chance. However, the larger studies in Table~\ref{tab:studies} show a similar pattern. They used the same beat protocol and the same self-report instrument, but the measure that best distinguished music with beats from music alone was heart rate in one study, systolic blood pressure in another and self-report in the third. We also observed this in our recent study on app-based mindfulness~\redcite{differentroutes2026}, where state anxiety returned to its initial level after listening to a soundscape, colouring and both combined, with no reliable differences between the three, while parietal alpha activity recovered and breathing slowed only when participants just listened. Reporting only the measures with significant results would give an incomplete picture in such cases. We therefore suggest that studies describe in advance what change is expected in each measure, and report which measures agreed and which did not. Where possible, this should also be assessed within participants, for example by examining whether those who report a larger reduction in anxiety also show a larger physiological change.

\subsection{Sensitivity of Each Measure}

It is difficult to interpret a non-significant result when a measure has little room to change. In our pilot, this was possibly the case for self-report and AU20. The median Tension-Anxiety score before the intervention was only between 3.5 and 4.5 on a scale of 0 to 36, and five of eight participants in Group A reported a score of zero afterwards. With such a floor effect, a further benefit of the beats would not be visible in the scores. We also did not measure anxiety before the visual search game, and it is therefore unclear how much anxiety the game induced. For AU20, a high proportion of the values was close to zero, which left little facial activity for a calming intervention to reduce.

A measure can also change for reasons other than anxiety. People blink less when they attend to a film clip, including clips of natural scenery~\cite{maffei2019spontaneous}, and our participants watched a cloud video during the recordings. The decrease in blink rate may therefore have been caused by engagement with the video as well as by reduced anxiety, and the comparison with Group C, which watched the same video, can only partly compensate for this. Reaction time improved in all groups, including the one without an intervention, most likely due to practice.

Given this, we suggest testing the sensitivity of each measure before the main study. This can be done by piloting the anxiety induction, checking the scores for floor effects before the intervention, and repeating the tasks without an intervention to estimate practice effects. Recruiting participants with elevated trait anxiety, as in recent studies~\cite{mallik2022effects, venkatesan2026music, mullen2026investigating}, could also help avoid floor effects.

\subsection{Main Comparison and Statistical Power}

In our pilot, Group A differed from Group C in self-report and blink rate, but this does not tell us whether the beats made a difference, because Group A also listened to music. The main comparison is the one between Groups A and B, for which our pilot only provides emerging evidence. This is not surprising given the sample size. With eight participants per group, a two-sided $t$ test at $\alpha=0.05$ reaches a power of 80\% only for very large effects ($d$ of about 1.5). For an effect of 0.45, the overall effect reported for binaural beats~\cite{garciaargibay2019efficacy}, the power is only about 13\%, and around 79 participants per group would be required to reach 80\%. The benefit of adding beats to music reported by Venkatesan et al.\ was of a similar size (standardised $\beta$ between $-0.46$ and $-0.49$)~\cite{venkatesan2026music}. Low power is also a problem for significant results, as small studies tend to overestimate effects and their findings are less likely to be true~\cite{button2013power}. We therefore interpret both the significant and the non-significant results of our pilot with caution.

The choice of control conditions is also important. Venkatesan et al.\ first conducted a study with 308 participants but could not separate the effect of the beats from that of the music, as there was no music-only condition~\cite{venkatesan2025beating}, and they addressed this in their second study~\cite{venkatesan2026music}. We had a similar limitation in our recent mindfulness study~\redcite{differentroutes2026}, where adding a soundscape to colouring brought no measurable physiological gain. This suggests that the benefits of two components do not necessarily add up, but the effect of the sound itself remained open, as we did not include a condition without an activity. For studies on beats, we recommend including the same music without beats and reporting the level of the beats relative to the music, as highly salient beats made music less effective~\cite{venkatesan2026music}. It would be interesting to investigate whether this also holds for binaural beats, and to directly compare binaural and monaural beats within the same music.

\subsection{Integration of Multimodal Signals}

Future work should focus on combining these signals rather than testing each of them separately. This has been shown to be beneficial for monitoring stress and anxiety. In our earlier work, combining photoplethysmography and thermal imaging led to 78.33\% accuracy in inferring perceived stress, compared with 68.53\% and 58.82\% when each was used alone~\cite{cho2019instant}. Likewise, combinations of electrooculography and electrodermal activity features outperformed single features in identifying state anxiety~\cite{dao2025using}. For intervention studies, latent variable models or data fusion techniques could be used to estimate changes in anxiety from multiple measures.

However, the integration of multimodal signals presents its own difficulties. Different modalities operate on different timescales, are subject to different noise characteristics, and may not be linearly related to the underlying affective construct. Blink entropy, for instance, has been shown to encode complex information about perceived task difficulty~\cite{cho2021rethinking}, whereas AU20 is more specifically tied to fear-related facial expressions~\cite{harrigan1996facial}, and the two may not coexist in response to a relaxation-oriented intervention. Recent advances in machine learning for physiological sensing, such as multidimensional attention~\cite{NEURIPS2024_af1c61e4}, together with the growing availability of multimodal physiological datasets~\cite{joshi2024ibvp}, may contribute to this goal by enabling richer extraction of physiological features from camera-based systems, such as the one used in the present study for eye-blink and AU extraction. A systematic review of social biofeedback systems~\cite{moge2022shared} has also shown the importance of the context in which physiological data are shared, which is relevant when multimodal measurements are used to provide feedback to users.

Such analyses are only possible if the data remain available. Without the raw data, we could not extract richer features such as blink entropy from our recordings or examine how the four measures were related to each other within participants. We encourage researchers to follow the reporting guidance for randomised pilot studies~\cite{eldridge2016consort} and to share anonymised data and analysis scripts at the time of publication.

\subsection{Practical Recommendations}

There is a need for the field to develop shared standards for multimodal evaluation of affective interventions, including guidelines for how to handle incongruent findings across measures and how to report the strengths and limitations of each modality. Based on the discussion above, we provide the following recommendations for future studies on subtle auditory interventions. Before data collection, researchers should describe the expected direction and size of the change in each measure and select one primary outcome. We recommend collecting each measure both before and after the anxiety induction, so that floor effects can be identified before the intervention starts. It is also important to consider what else can influence each measure in the chosen setting, and to include a no-intervention group when tasks or videos are repeated, so that the effects of practice and habituation can be estimated. To investigate the effect of beats, the same music without beats should be included, and the sample size should be determined for this comparison.

When reporting the results, researchers should describe which measures agreed and which did not, at the group level and also within participants where possible, and non-significant results should be included. The statistical tests and corrections should be reported together with the stimulus parameters, such as beat frequency, relative level and duration. Lastly, anonymised data and analysis scripts should be archived so that the results can be re-analysed in the future.

\subsection{Individual Variability}

Although not explored in the present study due to the modest sample size, individual variability in response to auditory interventions likely plays a significant role. Differences in baseline anxiety levels, auditory sensitivity, familiarity with classical music, and cognitive engagement during the intervention may all affect the outcomes. Physiological skin responses to music have been found to differ between music and non-music majors and between female and male listeners~\cite{peretti1974effects}, and meditation levels were on average higher for preferred music~\cite{ramdinmawii2017effect}. The benefit of beats also appears to depend on trait anxiety~\cite{mallik2022effects}. In addition, people differ in how they rate their own stress, and we normalised the self-reported scores of each person in our earlier work to address this~\cite{cho2019instant, cho2017deepbreath}.

This also points to the importance of investigating personalised approaches in the design of digital mental health interventions, where the same stimulus may not be equally effective for all users. The beat itself could be personalised, but the evidence is still limited. For example, Corona-Gonz\'alez et al.\ used the heart rate of each participant to personalise theta and beta beats, and found changes in electroencephalography (EEG) power compared with rest but no difference between the two~\cite{coronagonzalez2021personalized}. Wearable intervention devices that integrate physiological sensing with real-time feedback, such as shape-changing wristbands designed for anxiety regulation~\cite{liu2025shapeband}, are another feasible approach to delivering closed-loop, personalised interventions in daily settings. It would also be a fascinating topic to explore how individual differences in neural entrainment susceptibility moderate the response to binaural beat interventions, and whether adaptive, personalised delivery could enhance efficacy.

\subsection{Limitations and Future Work}

Firstly, the sample size ($n=24$, with 8 participants per group) was modest and limits the statistical power available for detecting differences between the groups. The participant population was demographically constrained (predominantly female, aged 18 to 30, non-music majors), which limits the generalisability of the findings. Furthermore, the use of a between-subject design, while justified to avoid familiarity effects, means that individual differences between the groups could have influenced the results. We did not measure trait anxiety and do not report the level of the beats relative to the music, although both have been found to influence the effect of beats~\cite{mallik2022effects, venkatesan2026music}. The intervention lasted 10 minutes, shorter than the 24 to 30 minutes in recent studies that combined beats with music~\cite{mallik2022effects, venkatesan2025beating, venkatesan2026music}. Given that the effect of binaural beats depends on the duration of exposure~\cite{garciaargibay2019efficacy}, a longer intervention could possibly have led to clearer differences, although music with beats was also found to reduce anxiety more than pink noise after 12 minutes~\cite{mullen2026investigating}. Lastly, the raw data are no longer available, which restricts further analysis.

Despite these limitations, the study offers useful observations for both auditory intervention and multimodal assessment research. It would be interesting to investigate, in future work, whether the pattern observed here replicates with larger and more diverse samples, and whether the use of richer physiological data, such as continuous EEG or electromyography (EMG)~\cite{guo2025portable}, would provide more sensitive channels for detecting subtle intervention effects. Contact-free physiological sensing modalities, including camera-based respiratory rate monitoring~\cite{cho2017robust} and thermal imaging of stress-induced nasal temperature variability~\cite{cho2019nose}, could also offer continuous, unobtrusive measurement during auditory interventions without disrupting the listening experience. The availability of open-source, low-cost physiological computing toolkits~\cite{joshi2023physiokit} is making it increasingly feasible to deploy such multimodal sensing in larger-scale and more ecologically valid study designs. In a related direction, the use of artistic physiological signal visualisation for mindfulness and relaxation~\cite{xu2023exploring} suggests that future interventions could combine auditory stimulation with real-time visual biofeedback to enhance user engagement.

\section{Conclusion}

In this paper, we discussed how subtle auditory interventions for anxiety should be assessed, together with a pilot study on alpha-frequency binaural beats embedded in classical music. Music with beats led to larger reductions in self-reported anxiety and eye-blink rate than no intervention, while the evidence for an added benefit of beats over music alone is still emerging and comes from blink rate only. Based on this and existing studies, we recommended that agreement between measures should be reported, that the sensitivity of each measure should be tested beforehand, that studies should be designed for their main comparison, and that multimodal signals should be integrated. We also provided practical recommendations for the design and reporting of future studies. All in all, the findings reported here, while exploratory, suggest that combining binaural beats with music is a promising direction for scalable, non-invasive mental wellbeing interventions. Future research should prioritise larger samples, richer physiological data, and improved methods for integrating subjective and objective measures to build on the preliminary observations presented in this work.

\section*{Transparency Statement}

This study was conducted several years prior to the present manuscript preparation. All analyses were performed on the original raw data at the time of the study. However, due to institutional data retention limitations over this period, raw data are no longer available for re-analysis or public release. The preserved outputs include summary statistics, statistical test results and data visualisations from the original analyses. Figures~\ref{fig:poms} and~\ref{fig:br} were redrawn from these visualisations, and the medians, quartiles and ranges in Table~\ref{tab:values} were read from them. The unit of blink rate is not specified in the preserved outputs, and its values are only used for comparisons between the groups. The chi-square statistics and Fisher's exact tests were computed for this manuscript from the preserved participant counts. Given these constraints, the work is presented as exploratory, and the findings should be interpreted accordingly.

\medskip

\bibliographystyle{unsrtnat}
\bibliography{references}

@article{adiasto2022music,
  title={Music listening and stress recovery in healthy individuals: A systematic review with meta-analysis of experimental studies},
  author={Adiasto, Krisna and Beckers, Debby G J and van Hooff, Madelon L M and Roelofs, Karin and Geurts, Sabine A E},
  journal={PLOS ONE},
  volume={17},
  number={6},
  pages={e0270031},
  year={2022},
  doi={10.1371/journal.pone.0270031}
}

@inproceedings{baltrusaitis2018openface,
  title={{OpenFace} 2.0: Facial behavior analysis toolkit},
  author={Baltru{\v{s}}aitis, Tadas and Zadeh, Amir and Lim, Yao Chong and Morency, Louis-Philippe},
  booktitle={Proceedings of the 13th IEEE International Conference on Automatic Face and Gesture Recognition (FG 2018)},
  pages={59--66},
  year={2018},
  doi={10.1109/FG.2018.00019}
}

@article{barrett2019emotional,
  title={Emotional expressions reconsidered: Challenges to inferring emotion from human facial movements},
  author={Barrett, Lisa Feldman and Adolphs, Ralph and Marsella, Stacy and Martinez, Aleix M and Pollak, Seth D},
  journal={Psychological Science in the Public Interest},
  volume={20},
  number={1},
  pages={1--68},
  year={2019},
  doi={10.1177/1529100619832930}
}

@article{becher2015intracranial,
  title={Intracranial electroencephalography power and phase synchronization changes during monaural and binaural beat stimulation},
  author={Becher, Ann-Katrin and H{\"o}hne, Marlene and Axmacher, Nikolai and Chaieb, Leila and Elger, Christian E and Fell, Juergen},
  journal={European Journal of Neuroscience},
  volume={41},
  number={2},
  pages={254--263},
  year={2015},
  doi={10.1111/ejn.12760}
}

@article{brown2020coherence,
  title={Coherence between subjective experience and physiology in emotion: Individual differences and implications for well-being},
  author={Brown, Casey L and Van Doren, Natalia and Ford, Brett Q and Mauss, Iris B and Sze, Jocelyn W and Levenson, Robert W},
  journal={Emotion},
  volume={20},
  number={5},
  pages={818--829},
  year={2020},
  doi={10.1037/emo0000579}
}

@article{button2013power,
  title={Power failure: Why small sample size undermines the reliability of neuroscience},
  author={Button, Katherine S and Ioannidis, John P A and Mokrysz, Claire and Nosek, Brian A and Flint, Jonathan and Robinson, Emma S J and Munaf{\`o}, Marcus R},
  journal={Nature Reviews Neuroscience},
  volume={14},
  number={5},
  pages={365--376},
  year={2013},
  doi={10.1038/nrn3475}
}

@article{chaieb2015auditory,
  title={Auditory beat stimulation and its effects on cognition and mood states},
  author={Chaieb, Leila and Wilpert, Elke Caroline and Reber, Thomas P and Fell, Juergen},
  journal={Frontiers in Psychiatry},
  volume={6},
  pages={70},
  year={2015},
  doi={10.3389/fpsyt.2015.00070}
}

@article{chee2024effects,
  title={The effects of music and auditory stimulation on autonomic arousal, cognition and attention: A systematic review},
  author={Chee, Zhong Jian and Chang, Chern Yi Marybeth and Cheong, Jean Yi and Malek, Fatin Hannah Binte Abdul and Hussain, Shahad and de Vries, Marieke and Bellato, Alessio},
  journal={International Journal of Psychophysiology},
  volume={199},
  pages={112328},
  year={2024},
  doi={10.1016/j.ijpsycho.2024.112328}
}

@inproceedings{cho2017deepbreath,
  title={{DeepBreath}: Deep learning of breathing patterns for automatic stress recognition using low-cost thermal imaging in unconstrained settings},
  author={Cho, Youngjun and Bianchi-Berthouze, Nadia and Julier, Simon J},
  booktitle={Proceedings of the 2017 Seventh International Conference on Affective Computing and Intelligent Interaction (ACII)},
  pages={456--463},
  year={2017},
  doi={10.1109/ACII.2017.8273639}
}

@article{cho2017robust,
  title={Robust tracking of respiratory rate in high-dynamic range scenes using mobile thermal imaging},
  author={Cho, Youngjun and Julier, Simon J and Marquardt, Nicolai and Bianchi-Berthouze, Nadia},
  journal={Biomedical Optics Express},
  volume={8},
  number={10},
  pages={4480--4503},
  year={2017},
  doi={10.1364/BOE.8.004480}
}

@article{cho2019instant,
  title={Instant {S}tress: Detection of perceived mental stress through smartphone photoplethysmography and thermal imaging},
  author={Cho, Youngjun and Julier, Simon J and Bianchi-Berthouze, Nadia},
  journal={JMIR Mental Health},
  volume={6},
  number={4},
  pages={e10140},
  year={2019},
  doi={10.2196/10140}
}

@inproceedings{cho2019nose,
  title={Nose {H}eat: Exploring stress-induced nasal thermal variability through mobile thermal imaging},
  author={Cho, Youngjun and Bianchi-Berthouze, Nadia and Oliveira, Manuel and Holloway, Catherine and Julier, Simon},
  booktitle={Proceedings of the 2019 8th International Conference on Affective Computing and Intelligent Interaction (ACII)},
  pages={566--572},
  year={2019},
  doi={10.1109/ACII.2019.8925453}
}

@inproceedings{cho2021rethinking,
  title={Rethinking {E}ye-blink: Assessing task difficulty through physiological representation of spontaneous blinking},
  author={Cho, Youngjun},
  booktitle={Proceedings of the 2021 CHI Conference on Human Factors in Computing Systems},
  pages={1--12},
  year={2021},
  doi={10.1145/3411764.3445577}
}

@article{coronagonzalez2021personalized,
  title={Personalized theta and beta binaural beats for brain entrainment: An electroencephalographic analysis},
  author={Corona-Gonz{\'a}lez, C{\'e}sar E and Alonso-Valerdi, Luz Mar{\'i}a and Ibarra-Zarate, David I},
  journal={Frontiers in Psychology},
  volume={12},
  pages={764068},
  year={2021},
  doi={10.3389/fpsyg.2021.764068}
}

@article{covid2021burden,
  title={Global prevalence and burden of depressive and anxiety disorders in 204 countries and territories in 2020 due to the {COVID-19} pandemic},
  author={{COVID-19 Mental Disorders Collaborators}},
  journal={The Lancet},
  volume={398},
  number={10312},
  pages={1700--1712},
  year={2021},
  doi={10.1016/S0140-6736(21)02143-7}
}

@article{dao2025using,
  title={Using electrooculography and electrodermal activity during a cold pressor test to identify physiological biomarkers of state anxiety: Feature-based algorithm development and validation study},
  author={Dao, Jadelynn and Liu, Ruixiao and Solomon, Sarah and Solomon, Samuel Aaron},
  journal={JMIRx Med},
  volume={6},
  pages={e69472},
  year={2025},
  doi={10.2196/69472}
}

@article{derryberry2002anxiety,
  title={Anxiety-related attentional biases and their regulation by attentional control},
  author={Derryberry, Douglas and Reed, Marjorie A},
  journal={Journal of Abnormal Psychology},
  volume={111},
  number={2},
  pages={225--236},
  year={2002},
  doi={10.1037/0021-843X.111.2.225}
}

@article{dewitte2020effects,
  title={Effects of music interventions on stress-related outcomes: A systematic review and two meta-analyses},
  author={de Witte, Martina and Spruit, Anouk and van Hooren, Susan and Moonen, Xavier and Stams, Geert-Jan},
  journal={Health Psychology Review},
  volume={14},
  number={2},
  pages={294--324},
  year={2020},
  doi={10.1080/17437199.2019.1627897}
}

@book{ekman1978facial,
  title={Facial Action Coding System: A Technique for the Measurement of Facial Movement},
  author={Ekman, Paul and Friesen, Wallace V},
  year={1978},
  publisher={Consulting Psychologists Press},
  address={Palo Alto, CA}
}

@article{eldridge2016consort,
  title={{CONSORT} 2010 statement: Extension to randomised pilot and feasibility trials},
  author={Eldridge, Sandra M and Chan, Claire L and Campbell, Michael J and Bond, Christine M and Hopewell, Sally and Thabane, Lehana and Lancaster, Gillian A},
  journal={BMJ},
  volume={355},
  pages={i5239},
  year={2016},
  doi={10.1136/bmj.i5239}
}

@article{elnazer2026music,
  title={Music and binaural beat interventions for young adults: A systematic review of effects on anxiety, sleep, and cognition},
  author={Elnazer, Hesham Yousry},
  journal={Acta Neuropsychiatrica},
  volume={38},
  pages={e15},
  year={2026},
  doi={10.1017/neu.2026.10057}
}

@article{eysenck2007anxiety,
  title={Anxiety and cognitive performance: Attentional control theory},
  author={Eysenck, Michael W and Derakshan, Nazanin and Santos, Rita and Calvo, Manuel G},
  journal={Emotion},
  volume={7},
  number={2},
  pages={336--353},
  year={2007},
  doi={10.1037/1528-3542.7.2.336}
}

@article{feng2014classical,
  title={Does classical music relieve math anxiety? {R}ole of tempo on price computation avoidance},
  author={Feng, Shan and Suri, Rajneesh and Bell, Monique},
  journal={Psychology \& Marketing},
  volume={31},
  number={7},
  pages={489--499},
  year={2014},
  doi={10.1002/mar.20710}
}

@article{garciaargibay2019efficacy,
  title={Efficacy of binaural auditory beats in cognition, anxiety, and pain perception: A meta-analysis},
  author={Garcia-Argibay, Miguel and Santed, Miguel A and Reales, Jos{\'e} M},
  journal={Psychological Research},
  volume={83},
  number={2},
  pages={357--372},
  year={2019},
  doi={10.1007/s00426-018-1066-8}
}

@article{giannakakis2017stress,
  title={Stress and anxiety detection using facial cues from videos},
  author={Giannakakis, G and Pediaditis, M and Manousos, D and Kazantzaki, E and Chiarugi, F and Simos, P G and Marias, K and Tsiknakis, M},
  journal={Biomedical Signal Processing and Control},
  volume={31},
  pages={89--101},
  year={2017},
  doi={10.1016/j.bspc.2016.06.020}
}

@inproceedings{guo2025portable,
  title={Portable rehabilitation system for stroke patients with hemiplegia using limb movement recognition and {EMG}},
  author={Guo, Bingchen and Kelly, Merlin Angel and Xu, Tianming and Li, Ziyi and Cho, Youngjun},
  booktitle={Proceedings of the Extended Abstracts of the CHI Conference on Human Factors in Computing Systems},
  pages={1--5},
  year={2025},
  doi={10.1145/3706599.3721187}
}

@article{harrigan1996facial,
  title={How do you look when feeling anxious? {F}acial displays of anxiety},
  author={Harrigan, Jinni A and O'Connell, Dennis M},
  journal={Personality and Individual Differences},
  volume={21},
  number={2},
  pages={205--212},
  year={1996},
  doi={10.1016/0191-8869(96)00050-5}
}

@article{hautus2021binaural,
  title={Can binaural beats facilitate autonomic recovery following exposure to an acute stressor?},
  author={Hautus, Michael J and Shepherd, Daniel and Giang, Edmund and Landon, Jason},
  journal={Complementary Therapies in Clinical Practice},
  volume={45},
  pages={101485},
  year={2021},
  doi={10.1016/j.ctcp.2021.101485}
}

@article{ingendoh2023binaural,
  title={Binaural beats to entrain the brain? {A} systematic review of the effects of binaural beat stimulation on brain oscillatory activity, and the implications for psychological research and intervention},
  author={Ingendoh, Ruth Maria and Posny, Ella S and Heine, Angela},
  journal={PLOS ONE},
  volume={18},
  number={5},
  pages={e0286023},
  year={2023},
  doi={10.1371/journal.pone.0286023}
}

@article{isik2017effectiveness,
  title={Effectiveness of binaural beats in reducing preoperative dental anxiety},
  author={Isik, B K and Esen, A and B{\"u}y{\"u}kerkmen, B and Kilin{\c{c}}, A and Menziletoglu, D},
  journal={British Journal of Oral and Maxillofacial Surgery},
  volume={55},
  number={6},
  pages={571--574},
  year={2017},
  doi={10.1016/j.bjoms.2017.02.014}
}

@article{joshi2023physiokit,
  title={{PhysioKit}: An open-source, low-cost physiological computing toolkit for single- and multi-user studies},
  author={Joshi, Jitesh and Wang, Katherine and Cho, Youngjun},
  journal={Sensors},
  volume={23},
  number={19},
  pages={8244},
  year={2023},
  doi={10.3390/s23198244}
}

@article{joshi2024ibvp,
  title={{iBVP} dataset: {RGB}-thermal {rPPG} dataset with high resolution signal quality labels},
  author={Joshi, Jitesh and Cho, Youngjun},
  journal={Electronics},
  volume={13},
  number={7},
  pages={1334},
  year={2024},
  doi={10.3390/electronics13071334}
}

@article{kojima2002blink,
  title={Blink rate variability in patients with panic disorder: New trial using audiovisual stimulation},
  author={Kojima, Maki and Shioiri, Toshiki and Hosoki, Toshihiro and Sakai, Miwako and Bando, Takehiko and Someya, Toshiyuki},
  journal={Psychiatry and Clinical Neurosciences},
  volume={56},
  number={5},
  pages={545--549},
  year={2002},
  doi={10.1046/j.1440-1819.2002.01052.x}
}

@article{liu2025shapeband,
  title={{ShapeBand}: Design of a shape-changing wristband with soft materials and physiological sensors for anxiety regulation},
  author={Liu, Yanting and Xu, Zihan and Oldfrey, Ben and Cho, Youngjun},
  journal={Information},
  volume={16},
  number={2},
  pages={101},
  year={2025},
  doi={10.3390/info16020101}
}

@article{mackintosh1983blink,
  title={Blink rate in psychiatric illness},
  author={Mackintosh, J H and Kumar, R and Kitamura, T},
  journal={British Journal of Psychiatry},
  volume={143},
  number={1},
  pages={55--57},
  year={1983},
  doi={10.1192/bjp.143.1.55}
}

@article{maffei2019spontaneous,
  title={Spontaneous blink rate as an index of attention and emotion during film clips viewing},
  author={Maffei, Antonio and Angrilli, Alessandro},
  journal={Physiology \& Behavior},
  volume={204},
  pages={256--263},
  year={2019},
  doi={10.1016/j.physbeh.2019.02.037}
}

@article{mallik2022effects,
  title={The effects of music \& auditory beat stimulation on anxiety: A randomized clinical trial},
  author={Mallik, Adiel and Russo, Frank A},
  journal={PLOS ONE},
  volume={17},
  number={3},
  pages={e0259312},
  year={2022},
  doi={10.1371/journal.pone.0259312}
}

@article{mauss2009measures,
  title={Measures of emotion: A review},
  author={Mauss, Iris B and Robinson, Michael D},
  journal={Cognition and Emotion},
  volume={23},
  number={2},
  pages={209--237},
  year={2009},
  doi={10.1080/02699930802204677}
}

@book{mcnair1971manual,
  title={Manual for the Profile of Mood States},
  author={McNair, Douglas M and Lorr, Maurice and Droppleman, Leo F},
  year={1971},
  publisher={Educational and Industrial Testing Service},
  address={San Diego, CA}
}

@inproceedings{moge2022shared,
  title={Shared user interfaces of physiological data: Systematic review of social biofeedback systems and contexts in {HCI}},
  author={Moge, Clara and Wang, Katherine and Cho, Youngjun},
  booktitle={Proceedings of the 2022 CHI Conference on Human Factors in Computing Systems},
  pages={1--16},
  year={2022},
  doi={10.1145/3491102.3517495}
}

@article{mullen2026investigating,
  title={Investigating the dose-response relationship between music and anxiety reduction: A randomized clinical trial},
  author={Mullen, Danielle K and Peng, Tianle and Stewart, Lauren and Mallik, Adiel and Russo, Frank A},
  journal={PLOS Mental Health},
  volume={3},
  number={1},
  pages={e0000355},
  year={2026},
  doi={10.1371/journal.pmen.0000355}
}

@inproceedings{NEURIPS2024_af1c61e4,
  title={{FactorizePhys}: Matrix factorization for multidimensional attention in remote physiological sensing},
  author={Joshi, Jitesh and Agaian, Sos S. and Cho, Youngjun},
  booktitle={Advances in Neural Information Processing Systems},
  volume={37},
  pages={96607--96639},
  year={2024},
  doi={10.52202/079017-3063}
}

@article{opartpunyasarn2022effect,
  title={The effect of binaural beat audio on anxiety in patients undergoing fiberoptic bronchoscopy: A prospective randomized controlled trial},
  author={Opartpunyasarn, Pornchai and Vichitvejpaisal, Pornpattana and Oer-areemitr, Nittha},
  journal={Medicine},
  volume={101},
  number={24},
  pages={e29392},
  year={2022},
  doi={10.1097/MD.0000000000029392}
}

@article{orozcoperez2020binaural,
  title={Binaural beats through the auditory pathway: From brainstem to connectivity patterns},
  author={Orozco Perez, Hector D and Dumas, Guillaume and Lehmann, Alexandre},
  journal={eNeuro},
  volume={7},
  number={2},
  eid={ENEURO.0232-19.2020},
  year={2020},
  doi={10.1523/ENEURO.0232-19.2020}
}

@article{ostertag2025binaural,
  title={Binaural beat stimulation as a tool to reduce preoperative anxiety in patients undergoing elective surgery and general anesthesia: Results from a randomized controlled trial},
  author={Ostertag, Julian and Zinn, Sebastian and Georgii, Marie-Therese and Niederle, Martin and Pinto Campos, Cristiana and Schneider, Gerhard and Hayden, Oliver and Kratzer, Stephan and Kreuzer, Matthias},
  journal={Biomedical Physics \& Engineering Express},
  volume={11},
  number={5},
  pages={055019},
  year={2025},
  doi={10.1088/2057-1976/adfa9d}
}

@article{padmanabhan2005prospective,
  title={A prospective, randomised, controlled study examining binaural beat audio and pre-operative anxiety in patients undergoing general anaesthesia for day case surgery},
  author={Padmanabhan, R and Hildreth, A J and Laws, D},
  journal={Anaesthesia},
  volume={60},
  number={9},
  pages={874--877},
  year={2005},
  doi={10.1111/j.1365-2044.2005.04287.x}
}

@article{peretti1974effects,
  title={Effects of music on anxiety as determined by physiological skin responses},
  author={Peretti, Peter O and Swenson, Kathy},
  journal={Journal of Research in Music Education},
  volume={22},
  number={4},
  pages={278--283},
  year={1974},
  doi={10.2307/3344765}
}

@inproceedings{puzi2013alpha,
  title={Alpha and beta brainwave characteristics to binaural beat treatment},
  author={Mohd Puzi, N S and Jailani, R and Norhazman, H and Mohamad Zaini, N},
  booktitle={Proceedings of the 2013 IEEE 9th International Colloquium on Signal Processing and its Applications (CSPA)},
  pages={344--348},
  year={2013},
  doi={10.1109/CSPA.2013.6530069}
}

@inproceedings{ramdinmawii2017effect,
  title={Effect of different music genre: Attention vs. meditation},
  author={Ramdinmawii, Esther and Mittal, Vinay Kumar},
  booktitle={Proceedings of the 2017 Seventh International Conference on Affective Computing and Intelligent Interaction Workshops and Demos (ACIIW)},
  pages={135--140},
  year={2017},
  doi={10.1109/ACIIW.2017.8272603}
}

@article{ratanalerdnawee2025nurse,
  title={Nurse-led binaural beat intervention for anxiety reduction in pterygium surgery: A randomized controlled trial},
  author={Ratanalerdnawee, Punchiga and Maiprasert, Mart and Klaphajone, Jakkrit and Khunngam, Pongsiri and Norchai, Phawit},
  journal={Nursing Reports},
  volume={15},
  number={8},
  pages={282},
  year={2025},
  doi={10.3390/nursrep15080282}
}

@article{vandenbosch2013familiarity,
  title={Familiarity mediates the relationship between emotional arousal and pleasure during music listening},
  author={van den Bosch, Iris and Salimpoor, Valorie N and Zatorre, Robert J},
  journal={Frontiers in Human Neuroscience},
  volume={7},
  pages={534},
  year={2013},
  doi={10.3389/fnhum.2013.00534}
}

@article{venkatesan2025beating,
  title={Beating stress: Music with monaural beats reduces anxiety and improves mood in a non-clinical population},
  author={Venkatesan, Tara and Demetriou, Andrew and Koops, Hendrik Vincent and Bowling, Daniel L},
  journal={Frontiers in Psychology},
  volume={16},
  pages={1539823},
  year={2025},
  doi={10.3389/fpsyg.2025.1539823}
}

@article{venkatesan2026music,
  title={Music with monaural beats for anxiety reduction and mood enhancement in individuals with moderate trait-anxiety},
  author={Venkatesan, Tara and Demetriou, Andrew and Hempel, Audrey and Micchi, Gianluca},
  journal={Frontiers in Human Neuroscience},
  volume={20},
  pages={1980343},
  year={2026},
  doi={10.3389/fnhum.2026.1980343}
}

@article{wiwatwongwana2016effect,
  title={The effect of music with and without binaural beat audio on operative anxiety in patients undergoing cataract surgery: A randomized controlled trial},
  author={Wiwatwongwana, D and Vichitvejpaisal, P and Thaikruea, L and Klaphajone, J and Tantong, A and Wiwatwongwana, A},
  journal={Eye},
  volume={30},
  number={11},
  pages={1407--1414},
  year={2016},
  doi={10.1038/eye.2016.160}
}

@article{xiong2025binaural,
  title={Binaural beats for perioperative anxiety and pain: A systematic review and meta-analysis},
  author={Xiong, Jialin and Jiang, Xin and Cai, Binyang and Zhao, Li and Zhang, Qiang and Luo, Jie},
  journal={Complementary Therapies in Medicine},
  volume={95},
  pages={103299},
  year={2025},
  doi={10.1016/j.ctim.2025.103299}
}

@article{xu2023exploring,
  title={Exploring artistic visualization of physiological signals for mindfulness and relaxation: A pilot study},
  author={Xu, Zihan and Cho, Youngjun},
  journal={arXiv preprint arXiv:2310.14343},
  year={2023},
  doi={10.48550/arXiv.2310.14343}
}

@article{yeh2025uplifting,
  title={Uplifting {M}oods: Augmented reality-based gamified mood intervention app with attention bias modification},
  author={Yeh, Yun Jung and Jo, Sarah S and Cho, Youngjun},
  journal={Software},
  volume={4},
  number={2},
  pages={8},
  year={2025},
  doi={10.3390/software4020008}
}

@inproceedings{zulkurnaini2012comparison,
  title={The comparison between listening to {Al-Quran} and listening to classical music on the brainwave signal for the alpha band},
  author={Zulkurnaini, Noor Ashikin and Abdul Kadir, Ros Shilawani S and Murat, Zunairah Hj and Mohd Isa, Roshakimah},
  booktitle={Proceedings of the Third International Conference on Intelligent Systems Modelling and Simulation (ISMS)},
  pages={181--186},
  year={2012},
  doi={10.1109/ISMS.2012.60}
}

@misc{differentroutes2026,
  title={Different routes to calm: Interaction modality shapes psychophysiological recovery from acute stress in app-based mindfulness},
  author={Jo, Sarah S and Lam, Jade and Cho, Youngjun},
  howpublished={Preprint},
  year={2026}
}

\end{document}